\documentclass[12pt]{iopart}

\usepackage{iopams}
\usepackage{braket}
\usepackage{dsfont}
\usepackage{graphicx}
\usepackage{url}
\usepackage{cite}
\usepackage[section]{placeins}


\providecommand{\eqref}[1]{(\ref{#1})}

\providecommand{\text}[1]{\mbox{#1}}
\begin{document}

\title[2DES in vacuum]{Many-Body Physics of Two-Dimensional Electrons in Vacuum: Comparison with Semiconductor Counterparts, Recent Progress, and Future Prospects}

\author[E Kawakami and A Jennings]{Erika Kawakami$^{1,2,3}$ and Asher Jennings$^{2}$}
\address{$^1$ Global Center for Science and Engineering (GCSE), Faculty of Science and Engineering, Waseda University, Tokyo 169-8555, Japan}
\address{$^2$ RIKEN Center for Quantum Computing (RQC), RIKEN, Wako, Saitama 351-0198, Japan}
\address{$^3$ RIKEN Pioneering Research Institute (PRI), RIKEN, Wako, Saitama 351-0198, Japan}

\ead{e2006k@gmail.com}
\vspace{10pt}

\begin{abstract}

This review introduces two-dimensional electron systems (2DESs) formed in vacuum above cryogenic substrates, such as electrons on liquid helium and solid neon, from the perspective of many-electron physics. Because the electrons reside in a nearly defect-free vacuum environment, largely free from material disorder, these systems provide clean platforms for exploring many-body physics governed by long-range, unscreened Coulomb interactions.

Throughout this review, we compare these 2DESs in vacuum with semiconductor 2DESs, highlighting how differences in confinement, effective mass, dielectric environment, and accessible density ranges determine their many-electron phases, from the classical Wigner crystal of floating electrons to the degenerate Fermi liquid of semiconductor 2DESs. We then discuss collective excitations, focusing on plasmons of electrons on liquid helium coupled to a resonator, and conclude with future prospects, including the quantum melting of the Wigner crystal, the coupling between plasmons and resonator photons in the quantum regime, and electrons in engineered periodic potentials.

\end{abstract}

%
%
%
%
%

\section{Introduction}

It was first theoretically predicted in 1969 that a two-dimensional electron system (2DES) could be formed on the surface of cryogenic substrates~\cite{Cole1969-my,shikin1970motion}. Since then, 2DESs have been experimentally realized on several cryogenic substrates, including liquid helium-3, liquid helium-4, solid neon, solid hydrogen, and solid deuterium~\cite{Williams1971,Sommer1971,Crandall1972-hj,Kajita1985-tz,Kajita1983-ri,Zavyalov-em,Monarkha2004Two-DimensionalSystems,Andrei1997Two-DimensionalSubstrates}. At sufficiently low temperatures, the space above these cryogenic substrates is vacuum, allowing electrons to be bound in surface states whose wavefunctions reside predominantly in vacuum. In this Review, we focus on electrons on liquid helium-4, the most extensively studied and cleanest of these systems, and on solid neon, which has recently attracted attention because its rigid surface, unlike the deformable surface of liquid helium, is free from surface waves that scatter electrons and remains stable at higher electron densities.

Two-dimensional electron systems have played a central role in condensed-matter physics for more than five decades. The first 2DES was realized in 1966 in silicon metal--oxide--semiconductor (MOS) inversion layers~\cite{Fowler1966}, followed by electrons on liquid helium~\cite{Williams1971,Sommer1971} and, later, GaAs/AlGaAs heterostructures~\cite{Dingle1978}. The most widely studied 2DESs today are realized at semiconductor heterointerfaces, such as GaAs/AlGaAs quantum wells or Si/SiGe heterostructures~\cite{Schaffler1997}. These semiconductor 2DESs have enabled numerous breakthroughs, including the integer and fractional quantum Hall effects~\cite{Klitzing1980,Tsui1982}, mesoscopic transport~\cite{Datta1997ElectronicSystems}, and semiconductor spin qubits~\cite{Hanson2007}. They are commonly referred to as two-dimensional electron gases (2DEGs), because at typical densities the electrons can be approximately regarded as an ideal Fermi gas. Here we use the more general term 2DES, since the electrons in vacuum interact strongly and cannot be regarded as an ideal gas; they can instead form liquid or crystalline phases.

Electrons floating in vacuum above cryogenic substrates represent a fundamentally different realization of a 2DES. Instead of being embedded inside a crystal lattice, the electrons reside in vacuum just above the substrate surface. The confinement mechanism is nevertheless conceptually similar to that in semiconductors: in both cases, electrons are trapped in a potential well formed at the interface between two different materials. In semiconductors, this well is created by band engineering~\cite{Ando1982,Datta1997ElectronicSystems}, i.e., by the conduction-band offset between different semiconductors. For floating electrons, the interface is instead between the cryogenic substrate and vacuum: an attractive image-charge potential arising from the dielectric polarization of the substrate, and a repulsive barrier at the surface (a negative electron affinity) and prevents electrons from entering them. The resulting surface-bound states have been described in detail in previous reviews~\cite{Monarkha2004Two-DimensionalSystems,Andrei1997Two-DimensionalSubstrates,Jennings2024-sb,Guo2025-zs}; we revisit them only briefly in Section~\ref{sec:formation}, focusing on the comparison with semiconductor 2DESs.

Because the electrons reside in vacuum, they are almost completely isolated from crystal defects, impurities, and lattice phonons that inevitably exist in semiconductor materials, resulting in the highest electron mobility reported in any 2DES~\cite{Shirahama1995-qo}. Moreover, without a surrounding dielectric medium, the Coulomb interaction between electrons is essentially unscreened. Despite these differences, floating-electron and semiconductor systems are both 2DESs, and many of the same concepts, such as subband quantization~\cite{Ando1982,Grimes1974-fg}, plasmons~\cite{Allen1977,Grimes1976-kr}, and Wigner crystallization~\cite{Andrei1988,Smolenski2021,Grimes1979-rv,Kajita1985-tz}, apply to both. Both can also be controlled with microfabricated gate electrodes, as in gate-defined semiconductor quantum dots~\cite{Hanson2007,Zwanenburg2013} and in electron traps and channels on helium and neon~\cite{Glasson2005-sw,Papageorgiou2005,Bradbury2011-ec,Rees2011-eq,Koolstra2019-mq,Zhou2022-nk}. The two systems can therefore be compared on an equal footing.

However, the two systems have rarely been discussed within a common framework, a situation that has recently begun to change. Semiconductor spin qubits emerged from research on semiconductor 2DESs~\cite{Hanson2007}, and the demonstration of qubits based on single electrons on solid neon~\cite{Zhou2022-nk,Zhou2023-iw,Li2025-em,Li2025-ci,Wang2026charge} has brought the two research communities into increasingly close contact. At the same time, advances in nanofabrication and superconducting microwave circuits have led both fields to adopt similar experimental techniques. While this convergence has been driven largely by quantum information science, and the two systems have already been compared as qubit platforms in a previous review~\cite{Jennings2024-sb}, such a comparison concerns mostly single electrons. Both systems are, however, equally rich platforms for many-body physics, for which no comparable review exists. In this Review, we take this complementary perspective. We first compare floating-electron and semiconductor 2DESs, highlighting their similarities and fundamental differences. We then discuss the energy scales and electronic phases of floating-electron 2DESs, followed by recent experimental progress on plasmons and their coupling to microwave resonators, and conclude with an outlook on future directions.

\section{Formation of 2DESs and Comparison with Semiconductor 2DESs}\label{sec:formation}

\begin{figure}[!htb]
    \centering
    \includegraphics[width=\linewidth]{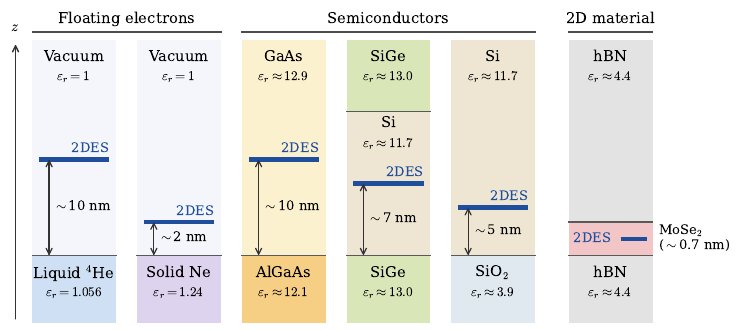}
   \caption{Schematic comparison of the vertical confinement in floating-electron, semiconductor, and two-dimensional-material 2DESs: electrons on liquid $^4$He and solid Ne, electrons at a GaAs/AlGaAs heterojunction, in a Si/SiGe quantum well, and in a Si MOS inversion layer, and electrons in hBN-encapsulated monolayer MoSe$_2$. Arrows indicate the average distance of the electrons from the interface; in MoSe$_2$, the electrons are confined within the atomic layer itself, whose thickness is indicated. The gap for Ne and the MoSe$_2$ layer are exaggerated for visibility. $\varepsilon_r$ denotes the relative permittivity ($\varepsilon_r=1.043$ for liquid $^3$He; values for Al$_{0.3}$Ga$_{0.7}$As and Si$_{0.7}$Ge$_{0.3}$ are shown for AlGaAs and SiGe; the value for hBN is the geometric mean of the in- and out-of-plane values, obtained from the refractive indices of hot-pressed polycrystalline hBN~\cite{Gatesman1993,Chen2025WC}). All distances are representative values~\cite{Grimes1976SpectroscopyHelium,Cole1969-my,Ando1982,Stern1984,Melnikov2015}. For floating electrons, they depend on the electric field applied perpendicular to the surface. For semiconductors, they are shown for electron densities of order $10^{11}$~cm$^{-2}$ and depend on the barrier composition, well width, electron density, doping, and gate voltage.}
    \label{fig:Comparison_z}
\end{figure}

Floating electrons are confined by the attractive image potential and the repulsive surface barrier. The image attraction is set by the relative permittivity of the substrate, which is only slightly larger than unity for cryogenic substrates ($\varepsilon_r=1.056$ for liquid $^4$He, $1.043$ for liquid $^3$He, and $1.244$ for solid neon~\cite{Monarkha2004Two-DimensionalSystems,Jin2020-ym,Zhou2022-nk}). Because these permittivities are close to unity, the induced image charge is only a small fraction of the electron charge, a few percent for liquid helium and about 10\% for solid neon. The electrons are therefore weakly bound and reside about 10~nm above the helium surface, whereas the stronger image attraction of neon brings them to within about 2~nm of the surface (Fig.~\ref{fig:Comparison_z}). The surface barrier arises from the Pauli exclusion principle: because the atomic orbitals of helium and neon are fully occupied, an electron entering the substrate must occupy higher-energy states, which costs an energy of $V_0\approx1$~eV for liquid $^4$He and $0.7$~eV for solid neon~\cite{Monarkha2004Two-DimensionalSystems,Jin2020-ym,Zhou2022-nk}. This barrier prevents the electrons from entering the substrate. Such a barrier forms only for closed-shell atoms or molecules with small, tightly bound electron clouds, which are hardly polarizable, so that this repulsion outweighs the attraction due to polarization~\cite{Cole1969-my}. Accordingly, neon, whose electrons are less tightly bound than those of helium, has a lower barrier. For argon and the heavier rare gases (krypton and xenon), which are also closed-shell atoms, the polarization attraction dominates and electrons enter the substrate instead of floating above it.

In semiconductor heterostructures, the confinement potential is set not only by the conduction-band offset but also by band bending and electrostatic potentials produced by doping and gate electrodes, and takes the form of either a finite quantum well or a triangular-like well depending on the device structure. In atomically thin semiconductors such as monolayer MoSe$_2$, by contrast, the electrons are confined within the atomic layer itself. The layer is usually encapsulated in hexagonal boron nitride (hBN), a wide-gap insulator that provides an atomically flat and clean dielectric environment. This system is included in the comparison because it represents a new class of 2DESs in which strongly correlated phases, such as Wigner crystals, have recently been observed~\cite{Smolenski2021,Zhou2021,Chen2025WC}. In all these systems, the confinement determines the vertical extent of the wave function and the position of the electron layer, which are compared for representative platforms in Fig.~\ref{fig:Comparison_z}.

Table~\ref{tab:comparison} summarizes typical parameters of floating-electron, semiconductor-heterostructure, and two-dimensional-material 2DESs, including the electron density $n_e$. Beyond the vertical confinement, a fundamental difference between floating electrons and electrons in solids lies in the effective mass $m^*$. Because floating electrons reside in vacuum rather than in a crystal, their mass is simply the bare electron mass, $m_e$. In contrast, electrons in semiconductors experience the periodic potential of the crystal lattice, and their effective mass is determined by the curvature of the conduction band of the host material. Consequently, the effective mass depends strongly on the semiconductor material. The electron density also differs: floating-electron systems generally have lower densities than semiconductor 2DESs (Table~\ref{tab:comparison}). On liquid helium, the density is limited by the electrohydrodynamic instability of the deformable liquid surface~\cite{Williams1982Collective,Shaban2013Properties}. Solid neon, with its rigid surface, is free from this instability, but the highest density reported so far remains well below those of semiconductor 2DESs~\cite{Kajita1985-tz}.

\begin{table}[tb]
\caption{\label{tab:comparison}Typical parameters of floating-electron, semiconductor, and two-dimensional-material 2DESs. The orbital energy is the energy difference between the ground and first excited states of the motion perpendicular to the interface ($z$); for He and Ne, the values are given for zero perpendicular electric field. For monolayer MoSe$_2$, in which the electrons are confined within the atomic layer, no such orbital energy is defined. The effective dielectric constant is $\varepsilon_{\mathrm{eff}}=(\varepsilon_1+\varepsilon_2)/2$ for the media on either side of the interface (Fig.~\ref{fig:Comparison_z}); for the Si/SiGe quantum well it lies between the values for Si and SiGe, and for hBN-encapsulated MoSe$_2$ it is set by hBN (see text). The electron densities are the highest reported values for floating electrons and typical values otherwise. The mobilities are low-temperature values: for liquid He and solid Ne, the highest values measured for surface-state electrons; for GaAs/AlGaAs and Si/SiGe, record peak mobilities; for Si MOS, the peak mobility of the high-mobility samples of Ref.~\cite{Kravchenko1994}; and for MoSe$_2$, the maximum Hall mobility reported in Ref.~\cite{Liu2025MoSe2}.}
\footnotesize
\setlength{\tabcolsep}{3pt}
\begin{tabular*}{\textwidth}{@{}l@{\extracolsep{\fill}}ccccc}
\br
 & Orbital energy ($z$) & $m^*/m_e$ & $n_e$ (cm$^{-2}$) & $\varepsilon_{\mathrm{eff}}$ & Mobility (cm$^2$/V\,s) \\
\mr
On liquid He & 126~GHz ($^4$He)~\cite{Cole1969-my,Grimes1974-fg,Grimes1976SpectroscopyHelium} & 1 & $3\times10^{9}$~\cite{Asfaw2019TransportElectrodes} & 1.03 & $1\times 10^{8}$~\cite{Shirahama1995-qo} \\
 & 71~GHz ($^3$He)~\cite{Cole1969-my,Isshiki2007-oa} & & & & \\
On solid Ne & 2--3~THz~\cite{Cole1969-my} & 1 & $3\times10^{10}$~\cite{Kajita1985-tz} & 1.12 & $1\times 10^{4}$~\cite{Kajita1984,Kajita1985-tz} \\
GaAs/AlGaAs & 4--8~THz~\cite{Wieck1987} & 0.067~\cite{Nakwaski1995} & $\sim10^{11}$~\cite{Chung2021} & $\approx13$ & $4\times10^{7}$~\cite{Chung2021} \\
Si/SiGe & 1--17~THz~\cite{Ciasca2009} & 0.19~\cite{Schaffler1997,Melnikov2014} & $\sim10^{11}$~\cite{Melnikov2014,Melnikov2015} & 12--13 & $2\times10^{6}$~\cite{Melnikov2015} \\
Si MOS & 1--4~THz~\cite{Kneschaurek1976} & 0.19~\cite{Ando1982} & $10^{11}$--$10^{12}$~\cite{Ando1982} & 7.8 & $7\times10^{4}$~\cite{Kravchenko1994} \\
Monolayer MoSe$_2$ & -- & 0.8~\cite{Larentis2018} & $\sim10^{12}$~\cite{Larentis2018,Chen2025WC} & 4.4 & $2\times10^{4}$~\cite{Liu2025MoSe2} \\
\br
\end{tabular*}
\end{table}

\section{Energy Scales and Phase Regimes of Floating-Electron 2DESs}

The differences in effective mass and dielectric environment summarized in Table~\ref{tab:comparison}
have profound consequences for the many-body states of a 2DES. The relevant
phase regime is determined by the competition among three characteristic
energy scales: the Coulomb interaction energy $E_\mathrm{C}$, the thermal energy $E_T$,
and the Fermi energy $E_\mathrm{F}$. These energy scales may be estimated as
\begin{equation}
E_\mathrm{C} = \frac{e^2\sqrt{\pi n_e}}
{4\pi\varepsilon_0\varepsilon_{\mathrm{eff}}},
\qquad
E_T = k_\mathrm{B} T,
\qquad
E_\mathrm{F} = \frac{\pi\hbar^2 n_e}{m^*},
\end{equation}
The effective dielectric constant $\varepsilon_{\mathrm{eff}}$ entering the
Coulomb energy depends on the dielectric environment of the electrons. When they reside at a planar interface
between two media, the image charge induced at the interface reduces the
interaction between a pair of electrons, and for separations large compared with
the distance to the interface the two contributions combine into $\varepsilon_{\mathrm{eff}}=(\varepsilon_{1}+\varepsilon_{2})/2$, where $\varepsilon_1$ and $\varepsilon_2$ are the relative permittivities $\varepsilon_r$ of the media on either side of the interface (Fig.~\ref{fig:Comparison_z})~\cite{Ando1982,Jackson1999}. Although floating electrons reside in vacuum, the image charges induced in the substrate still reduce the interaction at separations large compared with the electron height above the surface. For floating electrons, one medium is vacuum ($\varepsilon_1=1$) and the other is the cryogenic substrate with $\varepsilon_2$ close to unity, so that $\varepsilon_{\mathrm{eff}}\approx1.03$ for liquid $^4$He and $1.12$ for solid neon, and the Coulomb interaction is essentially unscreened. By contrast, in GaAs/AlGaAs and Si/SiGe heterostructures both media have $\varepsilon_r\approx12$--$13$, which reduces the Coulomb interaction by about an order of magnitude; in Si MOS and hBN-encapsulated MoSe$_2$, the lower permittivities of SiO$_2$ and hBN give smaller values of $\varepsilon_{\mathrm{eff}}$ (Table~\ref{tab:comparison}).
For floating electrons, however, a metallic electrode is often located beneath the substrate. If the helium film or neon layer has a
thickness $d$ above such an electrode, the image charge in the
electrode gives
\begin{equation}
U(r)=\frac{e^{2}}{4\pi\varepsilon_{0}\varepsilon_{\mathrm{eff}}}
\left(\frac{1}{r}-\frac{1}{\sqrt{r^{2}+4d^{2}}}\right),
\label{eq:image}
\end{equation}
which decays as $e^{2}d^{2}/2\pi\varepsilon_{0}\varepsilon_{\mathrm{eff}}r^{3}$ for $r\gg d$; that is, the electrode screens the Coulomb interaction, which then takes a dipole-like $1/r^{3}$ form. In the opposite limit $r\ll d$, Eq.~(\ref{eq:image})
reduces to the Coulomb form $e^{2}/4\pi\varepsilon_{0}\varepsilon_{\mathrm{eff}}r$ with $\varepsilon_{\mathrm{eff}}=(\varepsilon_{1}+\varepsilon_{2})/2$. For simplicity, we assume $r\ll d$ in the following, unless otherwise stated.

\begin{figure}
    \centering
    \includegraphics[width=\linewidth]{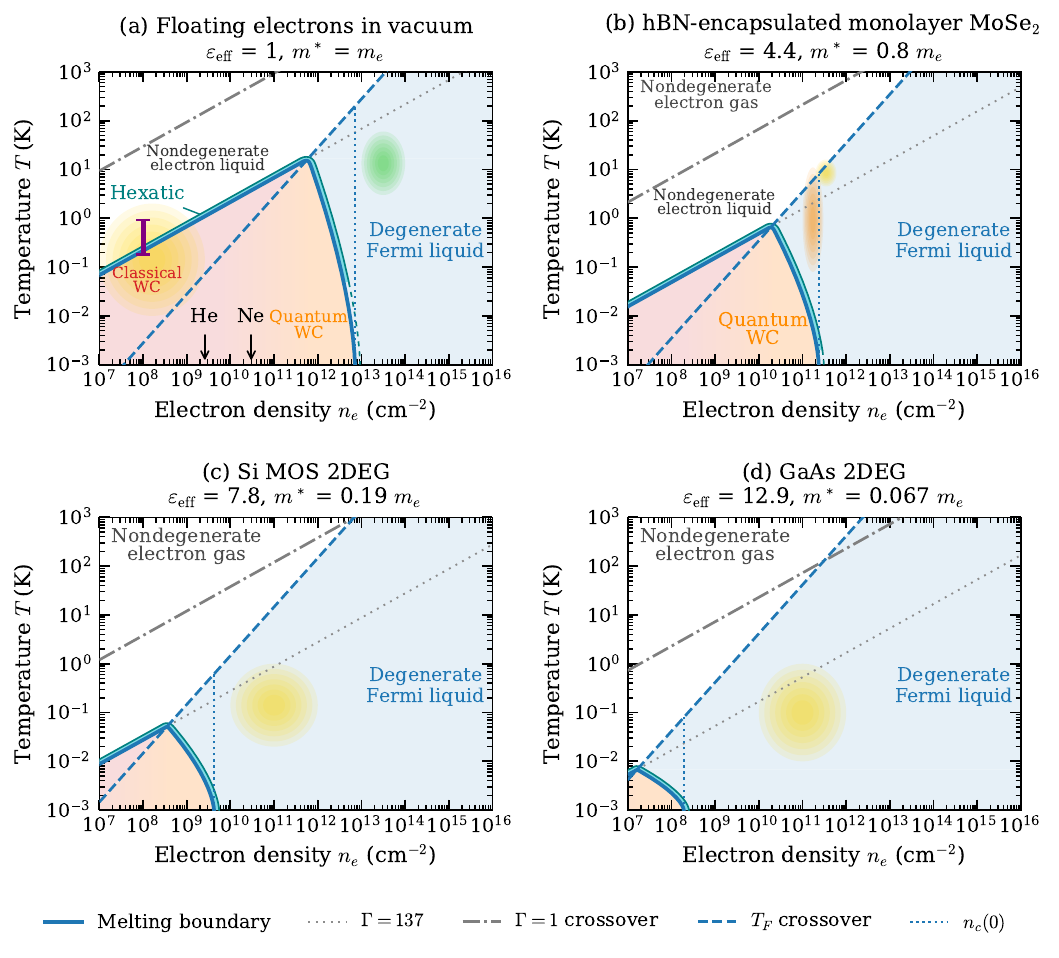}
\caption{Electron phase diagrams for (a) floating electrons in vacuum, (b) hBN-encapsulated monolayer MoSe$_2$, (c) Si MOS, and (d) GaAs 2DESs, with $\varepsilon_{\mathrm{eff}}$ and $m^{*}$ from Table~\ref{tab:comparison} (for simplicity, $\varepsilon_{\mathrm{eff}}=1$ and $m^{*}=m_e$ in (a)). WC denotes the Wigner crystal. The melting boundary follows $\Gamma_c=137$ in the nondegenerate regime; in the degenerate regime, the boundary $n_c(T)$ is schematically interpolated down to $n_c(0)$, taken at $r_s^c=40$. The band along the boundary indicates the hexatic phase predicted by the theory of two-dimensional melting~\cite{Kosterlitz1973,Halperin1978,Young1979} and is broadened for visibility; close to $T=0$, where no hexatic phase is expected, it is left unfilled and its edge is dashed. Below $T_\mathrm{F}$, the shading of the WC changes gradually from red to orange toward $n_c(0)$, indicating that zero-point motion and exchange become important only near quantum melting; no sharp boundary between the classical and quantum WC is implied. $T_\mathrm{F}$ assumes a twofold degeneracy in all panels, with the valley degeneracy of Si in (c) assumed to be lifted; in practice, both valleys are occupied once $E_\mathrm{F}$ exceeds the valley splitting, which lowers $T_\mathrm{F}$ by up to a factor of 2. Shaded regions indicate typical experimental regimes: in (a), electrons on helium (yellow) and electride surface electrons (green)~\cite{Kim2022-tc}; in (b), Refs.~\cite{Chen2025WC} (yellow) and~\cite{Smolenski2021} (orange). In (a), the arrows labelled He and Ne mark the highest electron density on liquid He, limited by the electrohydrodynamic instability of the surface~\cite{Williams1982Collective,Shaban2013Properties}, and the highest density reported on solid Ne. The purple bar in (a) marks the measurement of Ref.~\cite{Jennings2026-iv} at $n_e\approx10^{8}$~cm$^{-2}$, which crosses the melting boundary.}
    \label{fig:phase_diagram}
\end{figure}

Quantum degeneracy comes into play when the thermal energy becomes
comparable to the Fermi energy. For $E_T \gg E_\mathrm{F}$, the electrons are thermally
distributed over a number of states much larger than the number of electrons, so that each state
is rarely occupied and the Pauli exclusion principle plays no role. The
electrons then behave as classical particles obeying Boltzmann statistics. For
$E_T \ll E_\mathrm{F}$, by contrast, the electrons fill the lowest-energy states up to the
Fermi energy, the Pauli exclusion principle among the electrons governs their occupation, and the
system forms a degenerate Fermi system. The comparison between $E_T$ and $E_\mathrm{F}$ thus divides the phase
diagram into the classical (nondegenerate) regime for $T > T_\mathrm{F}$ and the
degenerate (quantum) regime for $T < T_\mathrm{F}$, where the Fermi temperature
follows from $E_\mathrm{F} = E_T$ as
\begin{equation}
T_\mathrm{F} = \frac{\pi\hbar^2 n_e}{k_\mathrm{B} m^*}.\label{eq:TF}
\end{equation}
This degeneracy boundary is shown by the blue dashed line in Fig.~\ref{fig:phase_diagram}.

When the Coulomb interaction dominates over the kinetic energy, the electrons
minimize their mutual repulsion by arranging themselves into a triangular
lattice, known as a Wigner crystal~\cite{Wigner1934}. Whether the system forms a Wigner crystal
is determined by the competition between the Coulomb interaction and the
kinetic energy of the electrons. This kinetic energy differs between the classical and degenerate regimes. In the classical regime, the
kinetic energy is thermal, $\sim k_\mathrm{B} T$; in the degenerate regime, the
electrons are so densely packed that, owing to the Pauli exclusion
principle, they cannot all settle into the lowest-energy states and instead
fill the states up to the Fermi energy. Their kinetic energy is therefore
$\sim E_\mathrm{F}$, which is set by the density rather than by the temperature. The relevant competition is therefore between $E_\mathrm{C}$ and $E_T$ in
the classical regime, and between $E_\mathrm{C}$ and $E_\mathrm{F}$ in the degenerate regime. In the classical regime, the competition is characterized by the plasma
parameter $\Gamma \equiv E_\mathrm{C}/E_T$, and the Wigner crystal melts at
$\Gamma = \Gamma_c \approx 137$~\cite{Grimes1979-rv}. The crystallization
temperature thus follows from $E_\mathrm{C} = \Gamma_c E_T$ as
\begin{equation}
T_c =
\frac{1}{\Gamma_c}
\frac{e^2\sqrt{\pi n_e}}
{4\pi\varepsilon_0\varepsilon_{\mathrm{eff}}k_\mathrm{B}}. \label{eq:Tc}
\end{equation}
In the degenerate regime, the corresponding
parameter is $E_\mathrm{C}/E_\mathrm{F}$, which coincides with the usual density parameter
$r_s = 1/(a_\mathrm{B}^*\sqrt{\pi n_e})$, where $a_\mathrm{B}^* = 4\pi\varepsilon_0\varepsilon_{\mathrm{eff}}\hbar^2/(m^* e^2)$
is the effective Bohr radius. The crystal melts at $r_s = r_s^c \approx 31$--$40$~\cite{Tanatar1989,Drummond2009}. This condition defines a critical density
\begin{equation}
n_c(0) = \frac{1}{\pi}
\left(
\frac{e^2 m^*}{4\pi\varepsilon_0\varepsilon_{\mathrm{eff}}\,r_s^c\hbar^2}
\right)^{2},\label{eq:nc}
\end{equation}
below which the degenerate 2DES forms a Wigner crystal. This value applies at $T=0$; at finite temperature, the critical density $n_c(T)$ decreases, because thermal fluctuations add to the zero-point motion of the electrons and thus help melt the crystal. Note that the
density dependence is opposite in the two regimes: in the classical regime,
increasing the density favors crystallization, since $E_\mathrm{C} \propto \sqrt{n_e}$
grows while $k_\mathrm{B} T$ is fixed; in the degenerate regime, increasing the
density instead suppresses crystallization, since the Fermi energy $E_\mathrm{F} \propto n_e$ grows faster than $E_\mathrm{C}$. As a result, the Wigner crystal occupies a bounded region of the $n_e$--$T$ plane, enclosed by the melting boundary (blue solid line in Fig.~\ref{fig:phase_diagram}): its high-temperature edge follows Eq.~\eqref{eq:Tc} in the classical regime, while its low-temperature edge terminates at $n_c(0)$ given by Eq.~\eqref{eq:nc} in the degenerate regime.

These phase boundaries depend on the material parameters listed in Table~\ref{tab:comparison}: the degeneracy boundary scales as $T_\mathrm{F} \propto n_e/m^*$, the classical crystallization temperature as $T_c \propto \sqrt{n_e}/\varepsilon_{\mathrm{eff}}$, and the critical density as $n_c(0) \propto (m^*/\varepsilon_{\mathrm{eff}})^2$. Figure~\ref{fig:phase_diagram} compares the resulting phase diagrams for (a) floating electrons, (b) hBN-encapsulated monolayer MoSe$_2$, and (c) Si MOS and (d) GaAs 2DESs, in order of decreasing interaction strength. In each panel, the yellow shaded region indicates the parameter regime typically realized in experiments. For reference, the green region in Fig.~\ref{fig:phase_diagram}(a) indicates the regime reached by electrons on the surface of an electride crystal, which, like floating electrons, are nearly decoupled from the host crystal~\cite{Kim2022-tc}.

Floating electrons (Fig.~\ref{fig:phase_diagram}(a)) have the bare electron mass and an essentially unscreened Coulomb interaction, so that their Wigner crystal extends to much higher temperatures and densities than in the other systems. Indeed, the Wigner crystal was first observed experimentally, at zero magnetic field, for electrons on liquid helium~\cite{Grimes1979-rv}, and its structure and dynamics have since been studied extensively~\cite{Gallet1982-ta,Shirahama1995-at,Ikegami2009-xf,Monarkha2012-sg}; it has also been observed for electrons on solid neon~\cite{Kajita1985-tz}. At the densities accessible on helium and neon (Table~\ref{tab:comparison}), $T_\mathrm{F}$ is far below $T_c$, and upon cooling the electrons crystallize classically long before becoming degenerate. Floating electrons are therefore an ideal platform for studying the classical Wigner crystal and its melting. As an example, our recent measurement across the melting transition at $n_e\approx10^{8}$~cm$^{-2}$ is indicated by the purple bar in Fig.~\ref{fig:phase_diagram}(a)~\cite{Jennings2026-iv}. At the highest densities, particularly on solid neon, where $T_\mathrm{F}$ approaches 1~K, the electrons can also become degenerate at accessible temperatures. Even there, however, the Coulomb interaction still dominates by far ($r_s\sim10^{2}$--$10^{3}$), so that genuinely quantum effects on the crystal remain weak (Section~\ref{sec:outlook}). Moreover, unlike the atomically smooth surface of liquid helium, the surface of solid neon is rough, and the resulting disorder poses a challenge comparable to that in Si MOS and GaAs. Electrides, ionic crystals in which some electrons are not bound to atoms but act as anions, offer a reference point here: on the surface of an electride crystal, such electrons form a two-dimensional electron liquid that extends up to about 3~\AA{} into the vacuum and hybridizes only weakly with the atomic orbitals of the crystal~\cite{Kim2022-tc}. Because their density is much higher, they lie in the quantum-degenerate part of essentially the same phase diagram (green region in Fig.~\ref{fig:phase_diagram}(a)), where signatures of a transition toward a hexatic phase have recently been reported~\cite{Kim2022-tc}.

In hBN-encapsulated monolayer MoSe$_2$ (Fig.~\ref{fig:phase_diagram}(b)), the effective mass is larger and $\varepsilon_{\mathrm{eff}}$ is smaller than in Si MOS and GaAs, which raises $n_c(0)$ into the range of experimentally accessible densities, though not as high as for floating electrons. At these densities, the electrons are degenerate at experimental temperatures, so that the system reaches the quantum Wigner-crystal regime; indeed, zero-field Wigner crystals have recently been reported in this system~\cite{Smolenski2021,Chen2025WC}.

By contrast, in Si MOS and GaAs 2DESs (Figs.~\ref{fig:phase_diagram}(c) and \ref{fig:phase_diagram}(d)), the large $\varepsilon_{\mathrm{eff}}$ weakens the Coulomb interaction and thus lowers both $T_c$ and $n_c(0)$, while the small $m^*$, particularly in GaAs, raises $T_\mathrm{F}$. At typical densities of $\sim10^{11}$~cm$^{-2}$ (Table~\ref{tab:comparison}), these systems therefore lie deep in the degenerate Fermi-liquid regime. This makes them ideal platforms for quantum phenomena of degenerate electrons, such as the integer and fractional quantum Hall effects~\cite{Klitzing1980,Tsui1982}. On the other hand, their Wigner-crystal phase occupies only the low-density, low-temperature corner of the phase diagram. Although such densities can be reached experimentally, disorder there localizes the electrons and the system becomes insulating, and it is difficult to distinguish a Wigner crystal pinned by disorder from a disorder-induced insulator in which the electrons are individually localized~\cite{Pudalov1993,KravchenkoSarachik2004}. Consequently, Wigner crystals in these systems have been observed mainly in strong magnetic fields, which quench the kinetic energy~\cite{Andrei1988}.

\section{Floating-Electron Plasmon Coupled to a Resonator}\label{sec:plasmon}

In this section, we introduce our recent study of many-body physics governed by long-range, unscreened Coulomb interactions: the plasmons of electrons on liquid helium in both the electron-liquid and Wigner-crystal phases, across the melting transition between them, and their strong coupling to an LC resonator~\cite{Jennings2026-iv}. Compared with the other 2DESs discussed above, a distinctive advantage of floating electrons for studying collective excitations is that the electron density can be varied over several orders of magnitude, from a few electrons up to about $10^{8}$~cm$^{-2}$ in this study. 

\begin{figure}[!htb]
    \centering
    \includegraphics{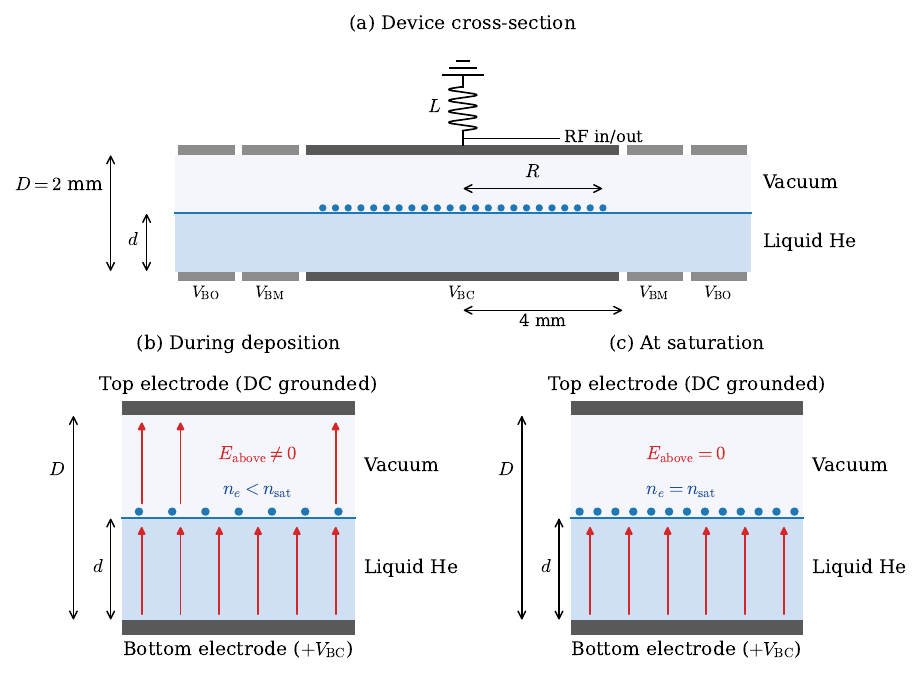}
    \caption{(a) Schematic cross-section of the device (not to scale). The electrodes are circular and concentric (Corbino geometry), so that the electrons form a circular pool; a three-dimensional view of the device is shown in Ref.~\cite{Jennings2026-iv}. Electrons are deposited onto liquid helium between two parallel plates of concentric electrodes. The top center electrode is connected to an inductor $L$ and forms the LC resonator; the bottom center electrode at $V_{\mathrm{BC}}$ sets the density, and the middle and outer bottom electrodes at $V_{\mathrm{BM}}=V_{\mathrm{BO}}$ act as a guard and set the radius $R$ of the electron pool. (b), (c) Parallel-plate model of the saturation density for a uniform electron sheet on a helium layer of depth $d\approx D/2$ between a bottom electrode at $+V_{\mathrm{BC}}$ and a DC-grounded top electrode. Red arrows indicate the electric field. (b) During deposition, part of the field passes through the surface and pulls further electrons onto it. (c) At saturation, the field above the sheet vanishes and all field lines from the bottom electrode terminate on the electrons, giving Eq.~(\ref{eq:nsat}).}
    \label{fig:saturation}
\end{figure}

The device and the measurements are described in detail in Ref.~\cite{Jennings2026-iv}; here we focus on how the plasmon frequency changes with the number of electrons, and thus with the electron density. The electrons are deposited from above by thermionic emission from a heated filament~\cite{Jennings2024-sb} onto a 1-mm-thick layer of liquid helium between two parallel plates separated by $D=2$~mm, each consisting of three concentric electrodes (center, middle, and outer; Fig.~\ref{fig:saturation}(a)). The top center electrode is connected to an inductor and forms part of the LC resonator, while DC voltages applied to the bottom electrodes confine the electrons laterally to a circular electron pool. The electrons are first deposited until the saturation density set by the voltage of the bottom center electrode $V_{\mathrm{BC}}$ is reached, and the radius $R$ of the pool is then controlled by the voltages $V_{\mathrm{BM}}$ and $V_{\mathrm{BO}}$ of the middle and outer bottom electrodes, which act as a guard.

The saturation density can be estimated in a simple parallel-plate model for a uniform pool (Figs.~\ref{fig:saturation}(b) and \ref{fig:saturation}(c)): an electron sheet floats on a helium layer of depth $d$ between a bottom electrode at a positive voltage $V_{\mathrm{BC}}$ and a DC-grounded top electrode, separated by $D$. The perpendicular electric field that presses the electrons against the surface, $E_\perp$, is the field produced by all charges other than the electron sheet itself, i.e., by the electrodes and the image charges induced in them. Let $E_{\mathrm{above}}$ and $E_{\mathrm{below}}$ denote the upward fields just above and just below the electron sheet. Both are fields in vacuum: $E_{\mathrm{below}}$ is the field in the thin vacuum gap between the sheet and the helium surface. Since the helium surface itself carries no free charge, continuity of the electric displacement gives $E_{\mathrm{below}}=\varepsilon_rE_{\mathrm{He}}$, where $E_{\mathrm{He}}$ is the field in the helium and $\varepsilon_r=1.056$ is the relative permittivity of liquid $^4$He. Each of $E_{\mathrm{above}}$ and $E_{\mathrm{below}}$ has two contributions. The first is $E_\perp$ and the second is the field generated by the uniformly charged sheet itself: because the electrons are negatively charged, it points toward the sheet, i.e., downward above the sheet and upward below it, with magnitude $en_e/2\varepsilon_0$ on each side. Therefore,
\begin{equation}
E_{\mathrm{above}}=E_\perp-\frac{en_e}{2\varepsilon_0},\qquad
E_{\mathrm{below}}=E_\perp+\frac{en_e}{2\varepsilon_0}.
\end{equation}
Eliminating $E_{\mathrm{below}}$ gives, for any electron density,
\begin{equation}
en_e=2\varepsilon_0\left(E_\perp-E_{\mathrm{above}}\right).
\label{eq:gauss}
\end{equation}
As long as $E_{\mathrm{above}}>0$, i.e., part of the field from the bottom electrode passes through the helium surface into the vacuum above (Fig.~\ref{fig:saturation}(b)), arriving electrons are pulled down onto the surface. The accumulating electrons screen this field, and deposition stops when $E_{\mathrm{above}}=0$ (Fig.~\ref{fig:saturation}(c)). Only at this saturation does Eq.~(\ref{eq:gauss}) reduce to $en_{\mathrm{sat}}=2\varepsilon_0E_\perp$. The sheet is then at the potential of the top electrode, so that $E_{\mathrm{He}}=V_{\mathrm{BC}}/d$ and $E_\perp=E_{\mathrm{below}}/2=\varepsilon_rV_{\mathrm{BC}}/2d$, which gives
\begin{equation}
n_{\mathrm{sat}}=\frac{2\varepsilon_0E_\perp}{e}=\frac{\varepsilon_0\varepsilon_rV_{\mathrm{BC}}}{e\,d},
\label{eq:nsat}
\end{equation}
in agreement with Ref.~\cite{Isshiki2007-oa}. In our device, the helium depth is set to $d\approx\varepsilon_rD/(\varepsilon_r+1)\approx D/2$, i.e., the helium surface lies approximately midway between the plates, so that $n_{\mathrm{sat}}\approx2\varepsilon_0\varepsilon_rV_{\mathrm{BC}}/(eD)$ and $E_\perp=(\varepsilon_r+1)V_{\mathrm{BC}}/(2D)\approx V_{\mathrm{BC}}/D$; for example, $V_{\mathrm{BC}}=10$~V and $D=2$~mm give $n_{\mathrm{sat}}\approx6\times10^{7}$~cm$^{-2}$. At this depth, the contributions of the image charges induced in the top and bottom electrodes cancel, so that $E_\perp$ remains $(\varepsilon_r+1)V_{\mathrm{BC}}/(2D)$ even when the density differs from $n_{\mathrm{sat}}$, e.g., when $V_{\mathrm{BC}}$ is changed after deposition. For other helium depths, $E_\perp$ depends on the electron density, as given by Eq.~(1) of Ref.~\cite{Isshiki2007-oa}.

For a uniform electron pool, the frequency of a radial plasmon mode can be estimated as~\cite{Ott-Rowland1982-bz,Glattli1985-fp,Jennings2026-iv}
\begin{equation}
\omega_p\approx\sqrt{\frac{e^{2}n_e k}{2m_e\varepsilon_0}\tanh\frac{kD}{2}}
\approx\sqrt{\frac{e V_{\mathrm{BC}} k}{m_e D}\tanh\frac{kD}{2}}
\quad(n_e=n_{\mathrm{sat}}),
\label{eq:plasmon}
\end{equation}
where the wave number $k$ is set by the boundary condition at the edge of the pool and is therefore inversely proportional to its radius, and the relative permittivity of liquid helium is approximated as $\varepsilon_r\approx1$. The second expression holds for a saturated pool, $n_e=n_{\mathrm{sat}}$, and follows by substituting Eq.~(\ref{eq:nsat}) with $d\approx D/2$ and $\varepsilon_r\approx1$. This shows that the plasmon frequency of a saturated pool increases as $\sqrt{V_{\mathrm{BC}}}$ and can thus be tuned with the voltage of the bottom electrode. More generally, Eq.~(\ref{eq:plasmon}) shows that the plasmon frequency can be tuned through both the electron density $n_e$ and the pool radius, which sets $k$. Note, however, that Eqs.~(\ref{eq:nsat}) and (\ref{eq:plasmon}) are only approximations. They assume a uniform density that drops abruptly to zero at the edge of the pool, whereas the actual density decreases gradually near the edge. This gradual decrease affects the shape of the plasmon mode, so that $k$ is not exactly given by the pool radius alone. An accurate calculation of the plasmon frequency requires the actual density profile, obtained by solving the Poisson equation for the device geometry, and the plasmon modes, obtained as eigenmodes of a self-consistent charge-density equation that is solved with the Green's function of the electrode geometry, as in Ref.~\cite{Jennings2026-iv}. 

\begin{figure}[!htb]
    \centering
    \includegraphics[width=\linewidth]{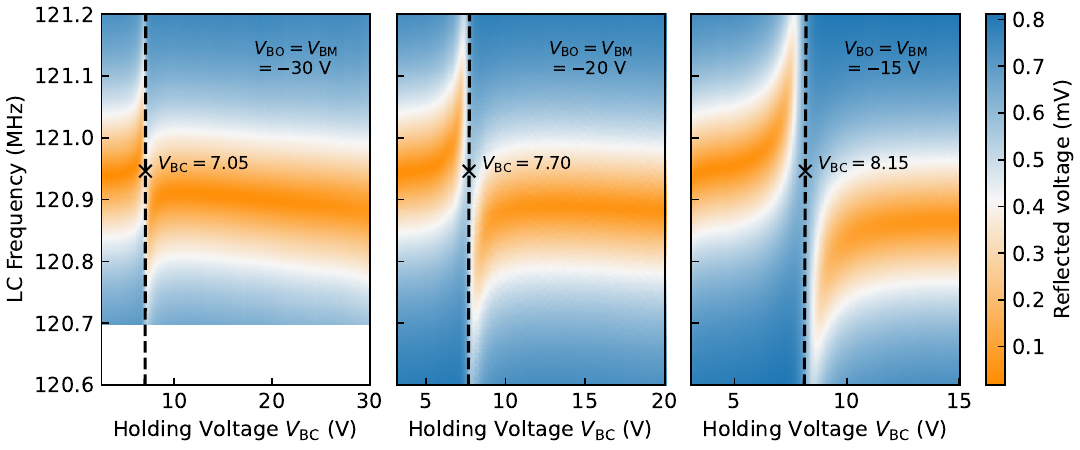}
    \caption{Reflection of the LC resonator as a function of the bottom center voltage $V_{\mathrm{BC}}$, swept from positive to negative, for guard voltages $V_{\mathrm{BM}}=V_{\mathrm{BO}}=-30$, $-20$, and $-15$~V (from left to right). As $V_{\mathrm{BC}}$ is decreased, the density $n_e=n_{\mathrm{sat}}(V_{\mathrm{BC}})$ and radius changes. The dashed black lines show the plasmon frequency of a saturated uniform pool at each $V_{\mathrm{BC}}$, given by Eq.~(\ref{eq:plasmon}) with $k$ from Table~\ref{tab:crossing} (see text). Apart from the avoided crossing, the resonance frequency in the left two panels ($V_{\mathrm{BM}}=V_{\mathrm{BO}}=-30$ and $-20$~V) gradually increases as $V_{\mathrm{BC}}$ is swept down. We attribute this to the decreasing number of electrons: independently of the coupling to the plasmon, the electrons add capacitance to the LC circuit, so that as they leave the pool, the capacitance decreases and the resonance frequency rises.}
    \label{fig:reflection}
\end{figure}

Figure~\ref{fig:reflection} shows the reflection of the LC resonator as a function of $V_{\mathrm{BC}}$, swept downward, for three guard voltages $V_{\mathrm{BM}}=V_{\mathrm{BO}}$. As $V_{\mathrm{BC}}$ is lowered, excess electrons leave the pool, so that at each $V_{\mathrm{BC}}$ the pool remains saturated, $n_e=n_{\mathrm{sat}}(V_{\mathrm{BC}})$. This differs from Ref.~\cite{Jennings2026-iv}, where the total number of electrons was kept fixed and the density was varied by changing the area of the pool. On the subsequent upward sweep, no plasmon signal is observed, because electrons are lost during the downward sweep.
The resonator mode near 120.9~MHz shows an avoided crossing at a voltage $V_{\mathrm{BC}}^*$, where the plasmon frequency matches the resonator frequency. Table~\ref{tab:crossing} lists $V_{\mathrm{BC}}^*$ for the three guard voltages, together with the saturation density obtained from Eq.~(\ref{eq:nsat}) and the wave number $k$ for which the second expression in Eq.~(\ref{eq:plasmon}) gives $\omega_p/2\pi=120.9$~MHz at $V_{\mathrm{BC}}=V_{\mathrm{BC}}^*$, obtained numerically. In a uniform disk-shaped pool of radius $R$, the density oscillation of a radial mode varies as $J_0(kr)$, and the radial current, proportional to its gradient, as $J_1(kr)=-J_0'(kr)$, where $J_n$ is the Bessel function of the first kind of order $n$; because this current must vanish at the edge of the pool, the fundamental radial mode satisfies $J_1(kR)=0$, i.e., $kR\approx3.83$~\cite{Glattli1985-fp,Jennings2026-iv}. The resulting pool radii, 3.3--3.6~mm (Table~\ref{tab:crossing}), are slightly smaller than the radius of the center electrode, 4~mm, and decrease as the guard voltage ($V_{\mathrm{BM}}=V_{\mathrm{BO}}$) becomes more negative, because the guard electrodes push the electrons toward the center.

\begin{table}[tb]
\caption{\label{tab:crossing}Parameters obtained from the avoided crossings in Fig.~\ref{fig:reflection}. $V_{\mathrm{BC}}^*$ is read off the measured spectra; $n_{\mathrm{sat}}$ follows from Eq.~(\ref{eq:nsat}) with $d=D/2=1$~mm, $k$ by solving the second expression in Eq.~(\ref{eq:plasmon}) numerically for $\omega_p/2\pi=120.9$~MHz, $R$ from $J_1(kR)=0$, i.e., $kR=3.83$, and $\mathrm{d}f_p/\mathrm{d}V_{\mathrm{BC}}=f_p/2V_{\mathrm{BC}}^*$ for fixed $k$.}
\footnotesize
\begin{tabular*}{\textwidth}{@{}c@{\extracolsep{\fill}}ccccc}
\br
$V_{\mathrm{BM}}=V_{\mathrm{BO}}$ (V) & $V_{\mathrm{BC}}^*$ (V) & $n_{\mathrm{sat}}$ ($10^{7}$~cm$^{-2}$) & $k$ ($10^{3}$~m$^{-1}$) & $R$ (mm) & $\mathrm{d}f_p/\mathrm{d}V_{\mathrm{BC}}$ (MHz/V) \\
\mr
$-15$ & 7.9 & 4.6 & 1.06 & 3.6 & 7.7 \\
$-20$ & 7.6 & 4.4 & 1.09 & 3.5 & 8.0 \\
$-30$ & 6.9 & 4.0 & 1.16 & 3.3 & 8.8 \\
\br
\end{tabular*}
\end{table}

A more negative guard voltage confines the electrons to a smaller pool and thus increases $k$, so that the resonance is reached at a lower density. For a fixed $k$, Eq.~(\ref{eq:plasmon}) gives $f_p=\omega_p/2\pi\propto\sqrt{V_{\mathrm{BC}}}$, so that near the resonance $\mathrm{d}f_p/\mathrm{d}V_{\mathrm{BC}}=f_p/2V_{\mathrm{BC}}^*\approx8$~MHz/V (Table~\ref{tab:crossing}). Across the frequency range of 0.6~MHz shown in Fig.~\ref{fig:reflection}, the plasmon frequency therefore changes within less than 0.1~V of $V_{\mathrm{BC}}$, so that the calculated plasmon line (dashed lines) appears nearly vertical on the scale of the figure.

The plasmon also probes the melting transition of the Wigner crystal, which we only briefly mention here. In Ref.~\cite{Jennings2026-iv}, the plasmon was followed across this transition at $n_e\approx10^{8}$~cm$^{-2}$ (purple bar in Fig.~\ref{fig:phase_diagram}(a)). Below about 250~mK, the detuning between the plasmon and the resonator changes markedly. This temperature is close to $T_c\approx0.22$~K expected from Eq.~(\ref{eq:Tc}) with $\Gamma_c=137$ at this density. In the Wigner crystal, the electrons deform the helium surface into a dimple lattice commensurate with the crystal, and the plasmon hybridizes with ripplons~\cite{Monarkha2004Two-DimensionalSystems,Monarkha2012-sg,Tsutsumi2024,Fisher1979,Monarkha1997,Monarkha1998}; the frequency of the resulting optical branch, $\sqrt{\omega_p^2+\omega_d^2}$, is raised by the frequency $\omega_d$ of the electrons oscillating in the dimples.

\section{Outlook}\label{sec:outlook}

We conclude with three directions for future studies of many-body physics with floating electrons: reaching the quantum melting of the Wigner crystal, either by increasing the density or by using thin helium films, on which the underlying electrode screens the electron--electron interaction; coupling plasmons to resonator photons in the quantum regime, which requires raising the plasmon frequency to the gigahertz range; and introducing periodic potentials defined by electrodes, which allow classical analogues of generalized Wigner crystals to be studied already at present densities and, once the quantum regime is reached, could realize quantum states such as generalized Wigner crystals and Mott insulators.

The first direction is to reach the quantum regime of the electron system and to address the quantum melting of the Wigner crystal, i.e., how the crystal turns into a Fermi liquid, driven by zero-point motion rather than by thermal fluctuations, as the density is increased past $n_c(0)$ (Fig.~\ref{fig:phase_diagram}). Whether this transition is direct or proceeds through intermediate phases~\cite{SpivakKivelson2004} remains under debate. In semiconductor 2DESs, the transition is entangled with disorder-induced localization~\cite{KravchenkoSarachik2004}. In monolayer MoSe$_2$, Wigner crystals have recently been observed close to the predicted quantum melting point, with the electrons already degenerate~\cite{Smolenski2021,Chen2025WC}, but disorder is not absent there either. Floating electrons approach the same transition from the opposite, classical side, and are still far from it. Floating electrons approach the same transition from the opposite, low-density and classical side, and are still far from it. If higher densities can be reached, however, they would allow the Wigner crystal to be followed continuously from classical melting to quantum melting within a single, essentially disorder-free system with an unscreened Coulomb interaction, complementary to MoSe$_2$.

Reaching this regime requires much higher densities than achieved so far. Even at the highest density on liquid helium, a few times $10^{9}$~cm$^{-2}$~\cite{Asfaw2019TransportElectrodes}, where the electrons become degenerate at the base temperature of a dilution refrigerator, about 10~mK (Fig.~\ref{fig:phase_diagram}(a)), $r_s\approx2\times10^{3}$: the zero-point motion of each electron amounts to less than 10\% of the lattice spacing, and exchange between neighboring electrons, which requires their wave functions to overlap, is exponentially small. To our knowledge, no signature of quantum effects in the Wigner crystal of electrons on helium has yet been observed. These effects become important only near the electron density $\sim10^{13}$~cm$^{-2}$ ($r_s\sim40$; Fig.~\ref{fig:phase_diagram}(a)), more than three orders of magnitude higher.

Two routes toward the quantum regime can be envisaged. The first is to use thin helium films, which have two effects. First, they support higher densities: the electrohydrodynamic instability that limits the density on bulk helium~\cite{Williams1982Collective,Shaban2013Properties} is relaxed on thin films and in narrow channels, and the highest observed density mentioned above was in fact measured with 200-nm-deep helium-filled microchannels~\cite{Asfaw2019TransportElectrodes}. Second, they reduce the Coulomb interaction: when the electron spacing exceeds the distance $d$ to the underlying electrode, the image charges screen the interaction, which becomes dipolar, $\propto d^2/r^3$ [Eq.~(\ref{eq:image})]. Because the dipolar interaction energy, $\propto n_e^{3/2}$, decreases faster with decreasing density than the Fermi energy, $\propto n_e$, the crystal then also melts quantum mechanically on the low-density side: in contrast to the unscreened case, where lowering the density favors the crystal, the electrons at sufficiently low densities remain a Fermi liquid even at zero temperature. For helium films about 10~nm thick, these two effects together are estimated to bring the quantum region of the phase diagram to experimentally accessible densities and temperatures~\cite{Peeters1983}. The film thickness thus provides a knob that tunes both the range of the interaction and the position of the quantum melting point. The second route is solid neon, whose rigid surface is free from the electrohydrodynamic instability and may therefore allow much higher densities than helium. In both cases, however, the challenge shifts to disorder: electrons on a thin film feel the roughness of the underlying substrate, and the surface of solid neon is itself rough. Progress will therefore depend on how clean and smooth these surfaces can be made.

Once higher densities are reached, the plasmon--resonator technique of Section~\ref{sec:plasmon} offers a natural probe~\cite{Jennings2026-iv}: because the plasmon responds to crystallization, it can be used to locate the melting boundary as a function of density and temperature and, through its real-time readout, to follow the melting dynamics, in which topological defects are expected to play an important role~\cite{Kosterlitz1973,Halperin1978,Young1979}.

The second direction concerns a different kind of quantum regime, which can be reached without increasing the density: that of the plasmon mode itself, rather than of the electron system. Plasmon modes at 4--8~GHz, matching the operating frequencies of superconducting resonators, have already been demonstrated for electrons on helium confined to smaller regions~\cite{Koolstra2019-mq,Mikolas2025-fb}. Since $\hbar\omega_p/k_\mathrm{B}\approx0.2$--$0.4$~K at 4--8~GHz, such modes satisfy $\hbar\omega_p\gg k_\mathrm{B}T$ at the base temperature of a dilution refrigerator, about 10~mK, so that, combined with the strong plasmon--resonator coupling demonstrated in Ref.~\cite{Jennings2026-iv}, the collective mode would behave quantum mechanically and could coherently exchange quantum information with microwave photons and, through them, with superconducting qubits~\cite{Jennings2026-iv}. This would allow quantum states of the collective mode, such as squeezed plasmons, to be prepared and detected, even though the electrons themselves remain a classical liquid or crystal.

The third direction is to impose a periodic potential on the electrons using microfabricated electrodes. In moir\'e superlattices of transition-metal dichalcogenides, the interplay between such a potential and the long-range Coulomb interaction gives rise to correlated insulating states, in which electrons are immobilized by their mutual repulsion rather than by the band structure~\cite{Regan2020,Xu2020}: at one electron per lattice site, the on-site Coulomb repulsion prevents electrons from hopping onto occupied sites, forming a Mott insulator, whereas at fractional fillings the long-range Coulomb repulsion arranges the electrons into a regular pattern of occupied sites, forming a generalized Wigner crystal~\cite{Regan2020,Xu2020,Li2021GWC,Li2024WMC}. Floating electrons offer a disorder-free and, at present densities, classical counterpart, in which the period and amplitude of the potential can be tuned by the electrode design and voltages. Numerical simulations in Ref.~\cite{Moskovtsev2020-jk} have shown that a one-dimensional periodic potential imposed on electrons on helium, even when much weaker than the electron--electron interaction, strongly changes the mobility of the electron liquid, most prominently when its period is close to that of the Wigner crystal that would form at lower temperatures. Extending such a potential to two-dimensional lattices with fractional fillings would provide a classical analogue of generalized Wigner crystals, in which the interplay between an external lattice and long-range electron correlations can be studied without disorder. If, in addition, the quantum regime discussed above is reached, floating electrons in such lattices could realize the quantum states themselves, such as generalized Wigner crystals and Mott insulators, in a clean, electrostatically defined lattice whose geometry and filling can be chosen freely.

\section*{References}
\bibliographystyle{iopart-num}
\bibliography{library_JJAP}

\end{document}